# Fabrication and optical characterization of $\alpha$-$Ga_2O_3$ waveguides for the visible-to-near-infrared wavelength range

Koudai Iijima[1], Hideo Otsuki[1], Sangmin Ji[2], Susumu Fukatsu[3], Riena Jinno*[1], Satoshi Iwamoto[1, 2]*

[1]*Research Center for Advanced Science and Technology, The University of Tokyo, 4-6-1 Komaba, Meguro-ku, Tokyo 153-8904, Japan*

[2]*Institute of Industrial Science, The University of Tokyo, 4-6-1 Komaba, Meguro-ku, Tokyo 153-8505, Japan*

[3]*Graduate School of Arts and Sciences, The University of Tokyo, 3-8-1 Komaba, Meguro-ku, Tokyo 153-8902, Japan*

*E-mail: jinno@iis.u-tokyo.ac.jp; iwamoto@iis.u-tokyo.ac.jp

We demonstrate single-crystalline $\alpha$-$Ga_2O_3$ ridge waveguides fabricated from mist-CVD-grown films on sapphire for visible-to-near-infrared integrated photonics. Light propagation was confirmed at 532, 633, and 830 nm, with typical propagation losses of 10–30 dB/cm at 633 nm. The propagation loss increased systematically with the density of microscopic sidewall pits. Notably, waveguides with exceptionally low pit densities showed no resolvable power decay over the measured propagation length. These results suggest that suppressing sidewall pit formation is a promising approach toward low-loss $\alpha$-$Ga_2O_3$ integrated photonics.

Photonic integrated circuits have been widely investigated for optical communication, signal processing, sensing, and quantum technologies. Silicon (Si) is the most established material platform because of its compatibility with mature complementary metal oxide semiconductor fabrication processes[1,2]. However, the relatively narrow bandgap of Si (1.1 eV) limits low-loss optical operation at visible and near-ultraviolet wavelengths. Extending integrated photonics toward these shorter wavelengths is important for applications including frequency metrology, quantum technologies, visible-light communications, spectroscopy, and biosensing[3]. Consequently, material platforms with wider bandgaps have attracted increasing interest for visible and ultraviolet integrated photonics.

Several alternative material platforms have been explored for this purpose. Silicon nitride (SiN) has become an important platform for visible integrated photonics because of its broad transparency and mature fabrication technology[4]. High-refractive-index oxides such as tantalum oxide ($Ta_2O_5$) and titanium oxide ($TiO_2$) have also been investigated for visible waveguides and resonators[5,6]. Aluminum nitride (AlN) offers a wide transparency window extending into the ultraviolet and has enabled integrated photonic devices at ultraviolet wavelengths[7]. These material systems provide different combinations of optical transparency, refractive index, nonlinear optical response, and fabrication compatibility. Exploring additional wide-bandgap and ultrawide-bandgap materials is therefore valuable for expanding the material choices available for short-wavelength integrated photonics.

Gallium oxide ($Ga_2O_3$), an ultra-wide-bandgap semiconductor, represents another promising candidate. $Ga_2O_3$ has been studied extensively for high-voltage power electronics[8-11] and solar-blind ultraviolet photodetectors[12], whereas its application to integrated photonics remains comparatively limited. Its ultrawide bandgap provides broad optical transparency and can reduce multiphoton absorption over a wide spectral range[13-16]. Several photonic functionalities have already been demonstrated. Er-doped amorphous $Ga_2O_3$ waveguides have provided on-chip optical gain in the telecommunication wavelength region[17], and $\beta$-$Ga_2O_3$ ridge waveguides have demonstrated optical propagation from the visible to the near infrared with a propagation loss as low as 3.7 dB/cm at 810 nm[18]. More recently, the potential of $Ga_2O_3$ for quantum photonics has also begun to emerge. A color center in $\beta$-$Ga_2O_3$ has been reported to emit in the telecommunication O-band and to exhibit optical and spin properties attractive for quantum information applications[19]. Room-temperature single-photon emission from defect centers in $\beta$-$Ga_2O_3$ has also been demonstrated in the visible range[20,21]. These developments highlight the broader potential of $Ga_2O_3$ as a material platform for integrated classical and quantum photonics.

Among the crystalline polymorphs of $Ga_2O_3$, most photonic studies have focused on the thermodynamically stable $\beta$-phase. The metastable $\alpha$-phase also possesses attractive optical properties. Corundum-structured $\alpha$-$Ga_2O_3$ has a bandgap of approximately 5.4 eV[22-24] and a refractive index of approximately 2.0 in the visible region[25]. Its approximately 1 eV wider bandgap compared with the $\beta$-phase is attractive for optical operation at shorter wavelengths and high optical intensities. Furthermore, single-crystalline $\alpha$-$Ga_2O_3$ films can be heteroepitaxially grown on sapphire substrates by mist chemical vapor deposition (mist-CVD)[22,26], molecular beam epitaxy[27], and metal-organic CVD (MOCVD)[28]. Despite these favorable properties, the suitability of single crystalline $\alpha$-$Ga_2O_3$ as an integrated photonic platform has not yet been extensively investigated.

In this study, we demonstrate ridge waveguides fabricated from single-crystalline $\alpha$-$Ga_2O_3$ films grown on *c*-plane sapphire substrates by mist-CVD. Optical propagation was experimentally confirmed at wavelengths of 532, 633, and 830 nm. Propagation losses measured at 633 nm were typically in the range of 10 to 30 dB/cm. A systematic comparison among nominally identical waveguides revealed that the propagation loss increased with the density of microscopic pits on the waveguide sidewalls. In contrast, waveguides with exceptionally low pit densities showed no resolvable power decay over the measured propagation length, although their propagation losses could not be quantitatively determined because the attenuation was comparable to or smaller than the coupling fluctuations among the devices. These results indicate that suppressing sidewall pits is a key route toward substantially reducing propagation loss. The demonstrated visible-to-near-infrared light propagation also highlights the potential of $\alpha$-$Ga_2O_3$ as a material platform for integrated photonics from the visible to the near-infrared.

$\alpha$-$Ga_2O_3$ was grown on a *c*-plane sapphire substrate at a growth temperature of 600 °C using a hot-wall type mist-CVD system[22,29,30]. Nitrogen was used as both the carrier gas and dilution gas. Gallium (III) tri-chloride ($GaCl_3$) was adopted as a Ga precursor, which was dissolved in a mixed solution of deionized water and hydrochloric acid. A 100-nm-thick sacrificial $SiO_2$ layer was deposited on the $\alpha$-$Ga_2O_3$ layer by plasma-enhanced CVD (PECVD) prior to lithography to facilitate the removal of a Ni hard mask after dry etching. Electron beam lithography (EBL) was then employed to define the waveguide and grating patterns. The 50-nm-thick Ni hard mask was deposited by electron beam (EB) evaporation, followed by a lift-off process. The sacrificial $SiO_2$ layer was dry-etched by $CHF_3/O_2$ plasma-based reactive ion etching (RIE). $\alpha$-$Ga_2O_3$ layer was dry-etched by $BCl_3/Cl_2$ inductively coupled plasma (ICP) RIE (Samco, RIE-101iP)[31]. The flow rates of $BCl_3$ and $Cl_2$ were both 10 sccm. The chamber pressure, ICP power, and bias power were set to 1.0 Pa, 200 W and 25 W, respectively. The Ni mask was removed by etching the underlying $SiO_2$ sacrificial layer with HF.

Figure 1(a) shows a scanning electron microscope (SEM) image of the fabricated ridge-type waveguides. To simultaneously observe the laser input and the waveguide output under an optical microscope, three 90° bends with a bend radius of 50 μm were incorporated into the waveguides. The total length of the straight waveguide sections was varied from 205 to 1,045 μm. Grating couplers were fabricated at both ends of the waveguides to enable free-space coupling to and from the waveguide [Fig. 1(b)]. A high-magnification SEM image of the straight waveguide section revealed relatively smooth sidewalls [Fig. 1(c)]. Figure 1(d) presents a cross-sectional SEM image of a representative device whose designed waveguide width ($w$) was 1.0 μm. The $\alpha$-$Ga_2O_3$ film thickness and $w$ estimated from the SEM image were ca. 240 nm and 1 μm, respectively. The sidewall angle of the fabricated waveguide was measured to be ca. 75°. The sapphire substrate beneath the $\alpha$-$Ga_2O_3$ was overetched to a depth of ca. 70 nm.

Guided modes were excited by coupling laser light from free space into one of the grating couplers located at the tapered end of the waveguide structure. Figure 2 shows charge coupled device (CCD) images of the fabricated waveguide captured during the measurement at excitation wavelengths ($\lambda$) of (a) 532 nm, (b) 633 nm and (c) 830 nm. The $w$ and the length of the straight section were ca. 1 μm and 205 μm, respectively. The polarization of the incident laser beam was set to the $y$-direction using a half-wave plate and a polarizer, while an analyzer placed in front of the CCD was oriented in the $x$-direction to reject stray input light through cross-polarization. Light from the grating output coupler was observed at all three wavelengths, confirming successful coupling and propagation of the guided modes over the wavelength range from 532 to 830 nm, which demonstrates the broadband waveguiding capability of the $\alpha$-$Ga_2O_3$ waveguides across the visible-to-near-infrared spectrum. For a TE-like guided mode, the electric field remains predominantly transverse to the local propagation direction. Therefore, after propagation through the three 90° bends, the output polarization is rotated by 90° with respect to the input polarization. The observed $x$-polarized output is therefore consistent with propagation of the TE-like mode.

Propagation losses of the fabricated $\alpha$-$Ga_2O_3$ waveguides at $\lambda = 633$ nm were evaluated by varying the total straight-section length from 205 to 1,045 μm and fitting the logarithm of the output power as a function of propagation length. The bend radius, number of bends, and incident optical power were fixed. The effective refractive index ($n_{eff}$) was calculated as a function of $w$ at $\lambda = 633$ nm by the two-dimensional finite-element method [Fig. 3(a)]. Here, the refractive indices of the $\alpha$-$Ga_2O_3$ core and the sapphire lower cladding were taken as 2.00 and 1.79, respectively, for polarization perpendicular to the $c$-axis, while 1.95 and 1.75, respectively, for parallel to the $c$-axis.[25] The height and sidewall angle of the waveguide extracted from the cross-sectional SEM image in Fig. 1(d) were used for the calculation. The dashed vertical line at $w$ = 1,050 nm corresponds to the experimentally measured waveguide width, indicating that the fabricated waveguide could mainly support the fundamental TE mode.

Figure 3(b) shows the output power as a function of the straight section length for five sets of waveguides (#1–#5), which were fabricated using an identical CAD layout at different positions on the sample. The extracted typical propagation losses for sets #2–#4 were in the range of 10–30 dB/cm. These values are of the same order of magnitude as, although somewhat higher than, the reported value of approximately 8 dB/cm for $\beta$-$Ga_2O_3$ waveguides at 633 nm[18]. For set #1, the output power exhibited noticeable fluctuations with varying waveguide length, likely due to device-to-device variations in coupling efficiency. This prevented an accurate evaluation of the propagation loss for this set. On the other hand, set #5 exhibited a propagation loss of 190 dB/cm, which was approximately one order of magnitude higher than the typical value. The SEM image of set #5 revealed a high density of microscopic side-wall pits [Fig. 3(c)]. In order to study the relationship between these pits and the propagation loss, we counted the pits along a 1-mm-long section of the sidewall for each waveguide set using bird’s-eye-view SEM images, with an approximate size threshold of 50 nm. As shown in Fig. 3(d), the propagation loss clearly increased with pit density. The three sets exhibiting typical performance (#2–#4) possessed approximately 200 pits /mm, while the poorly performing set (#5) displayed the pit density roughly an order of magnitude higher. Set #1, for which no reliable propagation loss could be extracted, showed approximately 10 pits/mm. These results reveal a positive correlation between sidewall pit density and propagation loss, suggesting that sidewall pits contribute to optical attenuation in the present devices. These pits were already observed in the Ni mask prior to $Ga_2O_3$ etching, suggesting that the mask morphology was transferred to the $Ga_2O_3$ during etching. Improving the quality of the Ni mask and optimizing fabrication steps such as lift-off are therefore expected to suppress pit formation.

We also investigated the dependence of the propagation loss on $w$. Figure 4 summarizes the propagation loss for devices with designed waveguide widths ranging from 400 nm to 1.0 μm, while all other geometrical parameters were kept constant. The propagation losses were extracted using the same procedure as described above. Over the investigated range of $w$, the propagation loss was typically on the order of tens of dB/cm, indicating that any dependence on the waveguide width was masked by the device-to-device variability observed for nominally identical devices, as discussed above. Nevertheless, a few individual device sets exhibited remarkably lower optical attenuation. For instance, a waveguide set with $w$ = 550 nm had an exceptionally low pit density of only 14 pits/mm and showed almost no discernible power decay over the measured length, as shown in Fig. 4 (b). Although a linear fit yielded a nominal propagation loss on the order of $10^{-1}$ dB/cm, the attenuation over the measured propagation length was comparable to or smaller than the device-to-device coupling fluctuations, preventing a quantitative determination of the propagation loss for this set. The absence of resolvable attenuation in this waveguide set, together with its exceptionally low pit density, is consistent with the observed correlation between pit density and propagation loss. These findings suggest that reducing sidewall pit formation is a promising approach toward achieving lower propagation losses. Quantitative evaluation of such low-loss waveguides will require longer propagation lengths and improved coupling reproducibility.

In conclusion, we demonstrated $\alpha$-$Ga_2O_3$ ridge waveguides fabricated on sapphire substrates, with optical propagation verified at wavelengths of 532, 633, and 830 nm. Although typical propagation losses remained on the order of several tens of dB/cm, a systematic comparison revealed a positive correlation between sidewall pit density and propagation loss. Waveguide sets with exceptionally low pit densities exhibited no resolvable power decay over the measured propagation length. These findings suggest that suppressing sidewall pit formation is a promising route toward reducing propagation loss. Furthermore, the wider bandgap of the α-phase compared with the β-phase is expected to extend the short-wavelength transparency range and may provide a larger margin against multiphoton absorption. Process optimization to suppress these sidewall defects, combined with the inherent merits of an ultrawide bandgap, could position single-crystalline $\alpha\text{-}Ga_2O_3$ as a promising platform for future integrated photonics in quantum technologies, sensing, and high-power visible-to-ultraviolet applications.

### Acknowledgments

This work was in part supported by JSPS KAKENHI Grant Numbers 25K22094 and 25K17958, JST CREST Grant Number JPMJCR25I2, and the Iketani Science and Technology Foundation (Grant No. 0351109-A).

## References

1) X. Chen, M. M. Milosevic, S. Stankovic, S. Reynolds, T. D. Bucio, K. Li, D. J. Thomson, F. Gardes, and G. T. Reed, Proc. IEEE **106**, 2101 (2018).
2) Z. Xiao, W. Liu, S. Xu, J. Zhou, Z. Ren, and C. Lee, Adv. Opt. Mater. **11**, 2301028 (2023).
3) X. Li, L. Chang, M. A. Tran, T. Komljenovic, J. E. Bowers, and K. Srinivasan, Nat. Photon. **18**, 1010 (2024).
4) A. Z. Subramanian, P. Neutens, A. Dhakal, R. Jansen, T. Clases, X. Rottenberg, F. Peyskens, S. Selvaraja, P. Helin, B. Du Bois, K. Leyssens, S. Severi, P. Deshpande, R. Baets, and P. Van Dorpe, IEEE Photonics J. **5**, 2202809 (2013).
5) S. Nedić, A. Gale, H. Quard, N. Coste, A. Zalogina, and I. Aharonovich, ACS Photonics **13**, 4914 (2026).
6) C. C. Evans, C. Liu, and J. Suntivich, Opt. Express **23**, 11160 (2015).
7) X. Liu, A. W. Bruch, Z. Gong, J. Lu, J. B. Surya, L. Zhang, J. Wang, J. Yan, and H. X.

Tang, Optica **5**, 1279 (2018).

8) S. J. Pearton, J. Yang, P. H. Cary, IV, F. Ren, J. Kim, M. J. Tadjer, M. A. Mastro, Appl. Phys. Rev. **5**, 011301(2018).

9) K. Sasaki, Appl. Phys. Express **17**, 090101 (2024).

10) Y. Oshima and E. Ahmadi, Appl. Phys. Lett. **121**, 260501 (2022).

11) M. Orita, H. Hiramatsu, H. Ohta, M. Hirano, and H. Hosono, Thin Solid Films **411**, 134 (2002).

12) D. Kaur and M. Kumar, Adv. Opt. Mater. **9**, 2002160 (2021).

13) Y. Sun, Z-g Li, Y. Fang, X. Wu, W. Zhou, Z. Jia, J. Yang and Y. Song, Appl. Phys. Lett. **120**, 032101 (2022).

14) X. Tian, H. Lu, T. Qian, W. Zhou, J. Yang, X. Yang, S. Ju, Z. Li, and Y. Song, Appl. Phys. Lett. **124**, 152112 (2024).

15) T. Li, M. J. H. Emon, R. Rahad, A. Chatterjee, V. Dalakoti, J. Liu, H. Yu, Z. Mi, S. Huang, and Y. Zhao, Opt. Mater. Express **15**, 2383 (2025).

16) H. Chen, H. Fu, X. Huang, J. A. Montes, T.-H. Yang, I. Baranowski, and Y. Zhao, Opt. Express **26**, 3938 (2018).

17) R. Liu, Z. Zhang, Z. Yang, W. Wang, K. Yan, M. Song, and R. Wang, Appl. Phys. Lett. **123**, 151109 (2023).

18) J. Zhou, H. Chen, H. Fu, K. Fu, X. Deng, X. Huang, T.-H. Yang, J. A. Montes, C. Yang, X. Qi, B. Zhang, X. Zhang, and Y. Zhao, Appl. Phys. Lett. **115**, 251108 (2019).

19) J. E. Stehr, M. Jansson, S. J. Pearton, J. S. McCloy, J. Jesenovec, B. L. Dutton, M. D. McCluskey, W. M. Chen, and I. A. Buyanova, Appl. Phys. Lett. **124**, 042104 (2024).

20) Y. Shi, Z. Xia, J. Meng, L. Zeng, J. Jiang, Z. Li, A. Wang, H. Yang, Z. Yin, and X. Zhang, Nat. Commun. **17**, 247 (2026).

21) Y. Shi, Z. Xia, L. Zeng, W. Liu, X. Wang, Z. Li, J. Jiang, Z. Yin, X. Zhang, and J. Meng, Laser Photonics Rev., e71895 (2026).

22) D. Shinohara, and S. Fujita, Jpn. J. Appl. Phys. **47**, 7311 (2008).

23) K. Kaneko, K. Uno, R. Jinno, and S. Fujita, J. Appl. Phys. **131**, 090902 (2022).

24) M. Hilfiker, U. Kilic, M. Stokey, R. Jinno, Y. Cho, H. G. Xing, D. Jena, R. Korlacki, M. Schubert, Appl. Phys. Lett. **121**, 052101 (2022).

25) M. Hilfiker, U. Kilic, M. Stokey, R. Jinno, Y. Cho, H. G. Xing, D. Jena, R. Korlacki, M. Schubert, Appl. Phys. Lett. **119**, 092103 (2021).

26) K. Kaneko, H. Kawanowa, H. Ito and S. Fujita, Jpn. J. Appl. Phys. **51**, 020201 (2012).

27) R. Jinno, C. S. Chang, T. Onuma, Y. Cho, S. T. Ho, D. Rowe, M. C. Cao, K. Lee, V. Protasenko, D. G. Schlom, D. A. Muller, H. G. Xing, D. Jena, Sci. Adv. **7**, eabd5891 (2021).

28) A. F. M. A. U. Bhuiyan, Z. Feng, H. L. Huang, L. Meng, J. Hwang, H. Zhao, APL Mater. **9**, 101109 (2021).

29) R. Jinno, K. Kaneko and S. Fujita, AIP Advances **10**, 115013 (2020).

30) R. Jinno, N. Yoshimura, K. Kaneko, and S. Fujita, Jpn. J. Appl. Phys. **58**, 120912 (2019).

31) H. Okumura, T. Tanaka, Jpn. J. Appl. Phys. **58**, 120902 (2019).

# Figures

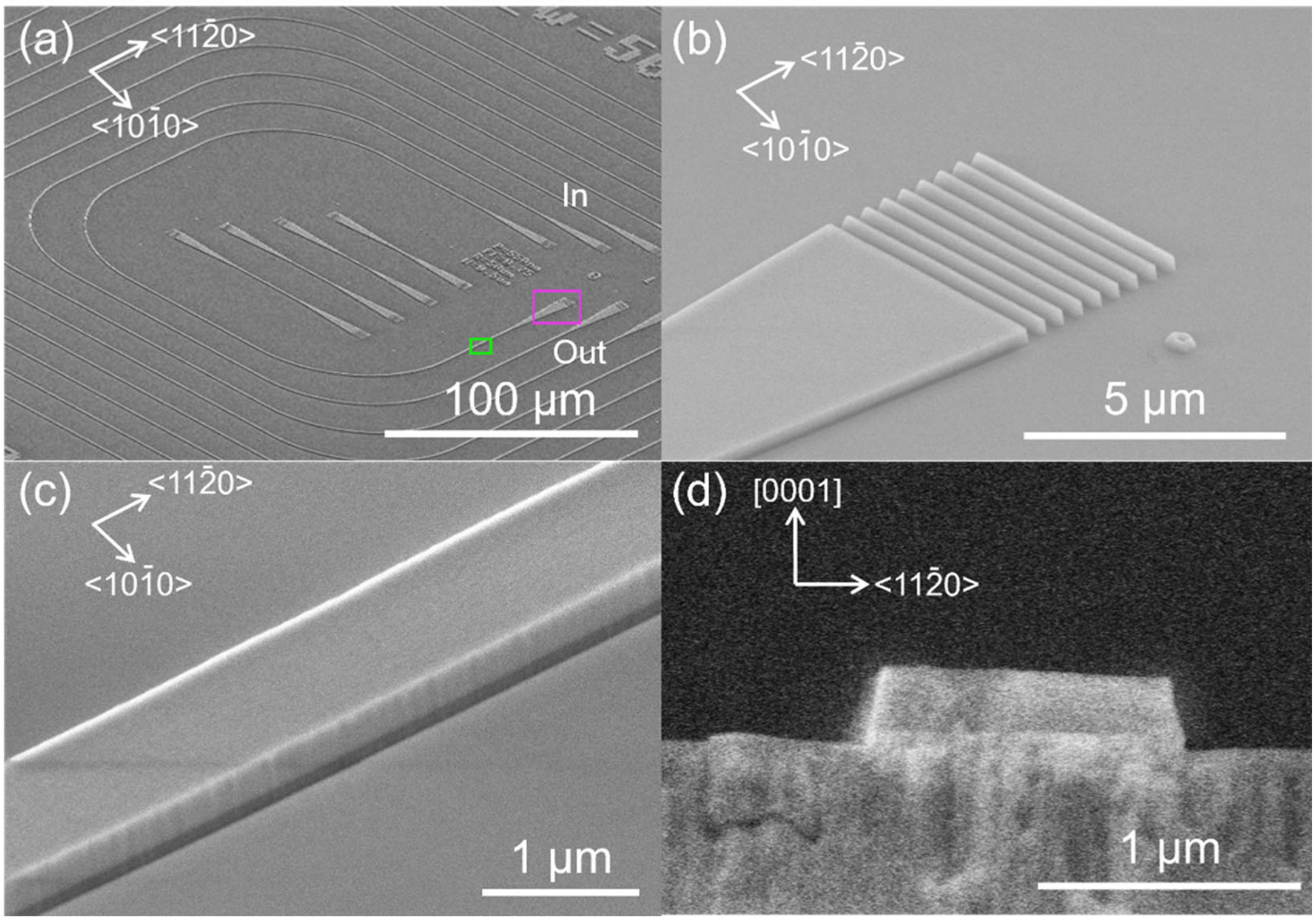

**Fig. 1.** SEM images of the fabricated □-$Ga_2O_3$ waveguides. (a) Bird’s eye view of the fabricated devices with different waveguide lengths. The labels “In” and “Out” indicate the input and output sides of the waveguides, respectively. The magenta and green boxes indicate the regions enlarged in (b) and (c), respectively. (b) Enlarged view of the grating coupler and the tapered section connecting to the waveguide. (c) Enlarged view of the waveguide structure. (d) Cross-sectional view of a representative waveguide structure.

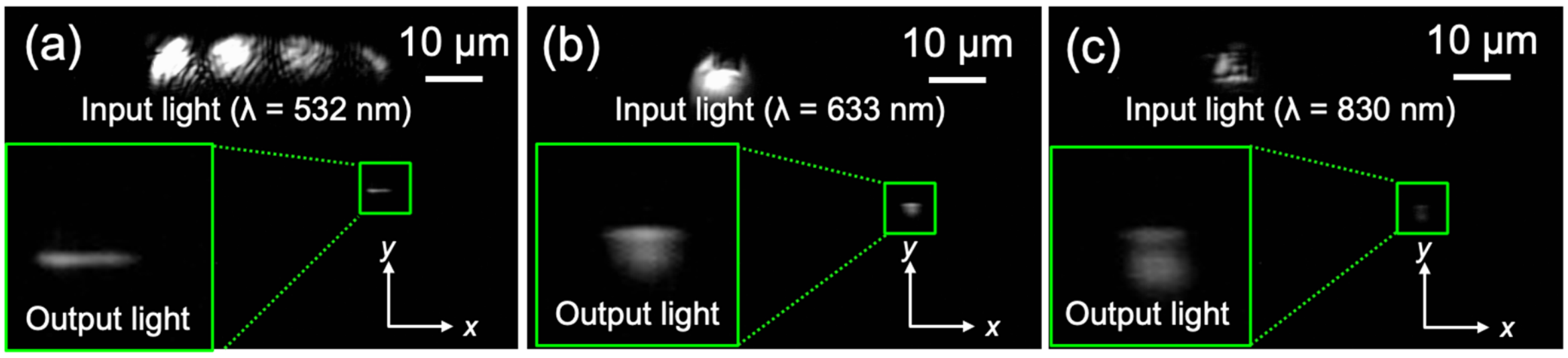

**Fig. 2.** CCD images showing light propagation in the $\alpha$-$Ga_2O_3$ waveguides under grating-coupled excitation: $\lambda$ = (a) 532 nm, (b) 633 nm, and (c) 830 nm.

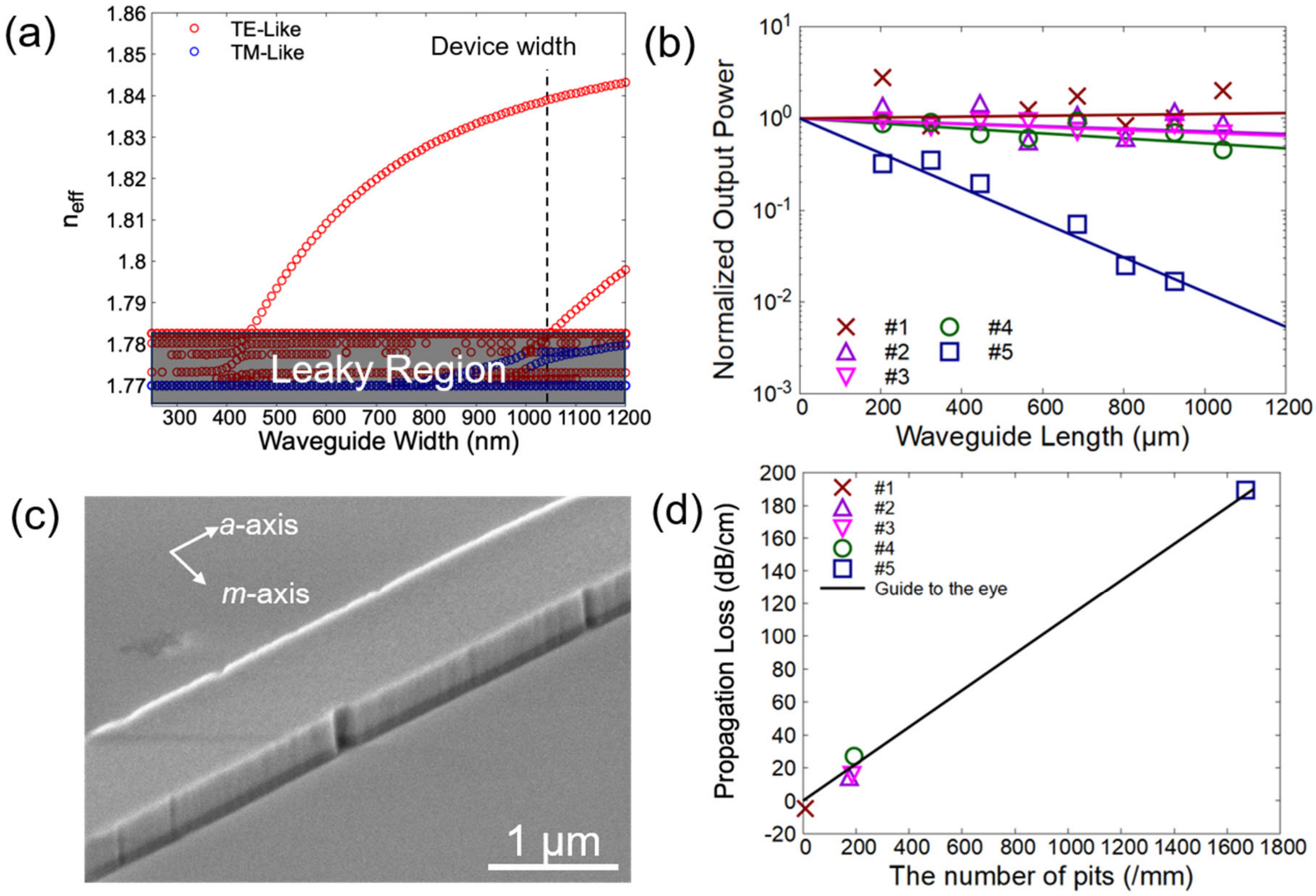

**Fig. 3.** (a) Calculated effective refractive indices as a function of waveguide width at $\lambda$ = 633 nm. (b) Normalized output power as a function of the total waveguide length at $\lambda$ = 633 nm. (c) SEM image showing microscopic pits formed on the waveguide sidewall. (d) Measured propagation loss at $\lambda$ = 633 nm as a function of the pit density. The value plotted for set #1 represents a nominal fit result.

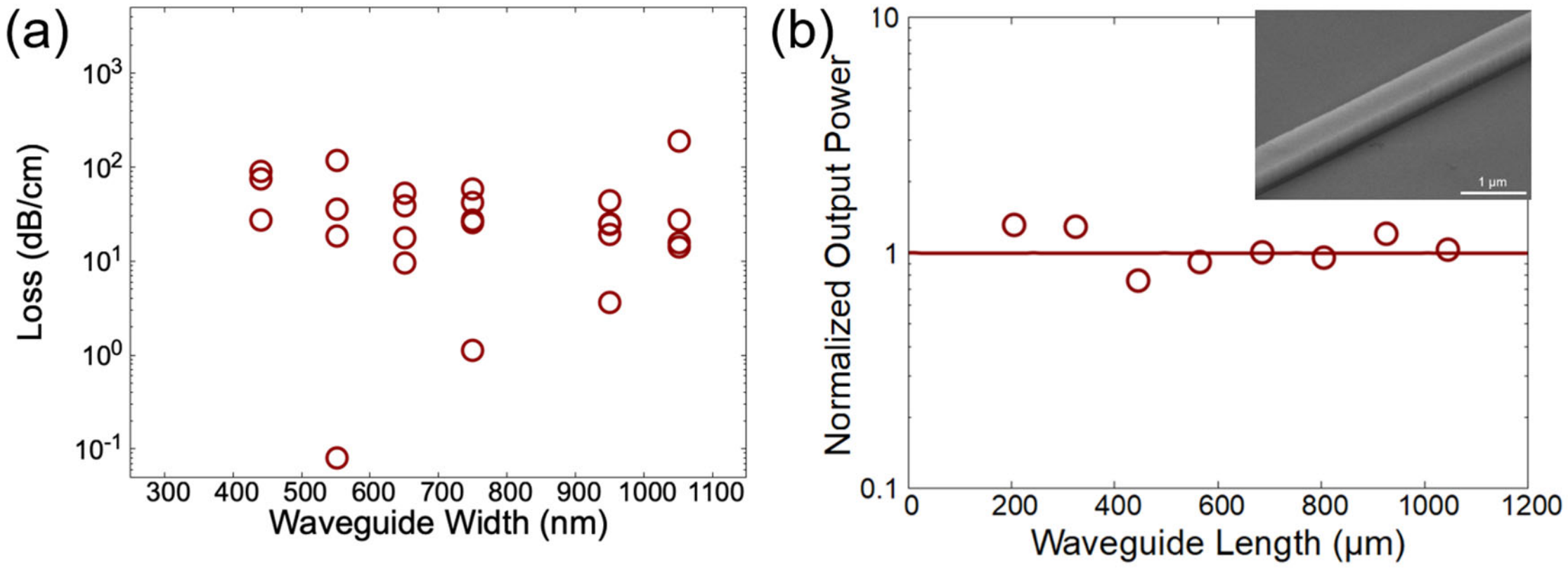

**Fig. 4.** (a) Measured propagation loss at $\lambda$ = 633 nm as a function of waveguide width. (b) Normalized output power as a function of the waveguide length for a waveguide set with $w$ = 550 nm and an exceptionally low pit density. The inset shows a representative SEM image of the corresponding waveguide sidewall.